%% file: arXiv.tex
\documentclass{article}
\input{Conventions.tex}

\usepackage{geometry}                
\usepackage{graphicx}
\usepackage{amssymb}
\usepackage{epstopdf}
\usepackage{enumitem}
\usepackage{booktabs}
\usepackage{tikz}
\usepackage{pgfplots}
\title{On the rarity of technological life under major evolutionary transitions}
\author{Daniel Andrés Díaz--Pachón}
\date{}                                           

\begin{document}
\maketitle

\begin{abstract}
Brandon Carter's hard-steps model argues that because technological life emerged on Earth on a timescale comparable to the Sun's main-sequence lifetime, technological life is likely rare across the universe. Standard Bayesian analyses of Carter's trichotomy (fast, comparable, and slow evolutionary timescales) suffer from two persistent limitations: anthropic truncation of the likelihood and arbitrary bounded priors on transition rates. We remove both limitations by reformulating Carter's model through
continuous-time phase-type distributions and maximum-entropy upper bounds over rate-constrained families. Because an upper bound far below unity suffices to certify rarity inside Earth's habitable window, indexing rate thresholds across $N$ major evolutionary transitions yields a sharp verdict: emergence probabilities decay exponentially under slow rates (and per-step comparable rates at moderate $N$), decline further under mass extinctions, and collapse doubly exponentially under fast rates. Total-time comparable rates remain formally inconclusive, yet even best-case homogeneous rates provide little support for commonness.
\end{abstract}

\section{Introduction}

Nine years after having formulated his argument for cosmological fine-tuning \cite{Carter1974}, Carter extended it to astrobiology, proposing that major evolutionary transitions (METs) are also subject to the anthropic principle \cite{Carter1983}. Indeed, considering the lifetime of our sun $\tau_s$ and the time required by evolution to produce technological life $\tau_t$, Carter realized that there are only three mutually exclusive possibilities:
\begin{enumerate}[nosep, label ={\bfseries C\arabic*}]
	\item\lb{C1} The sun's lifetime is orders of magnitude larger than the required time for technological life: $\tau_s \gg \tau_t$;
	\item\lb{C2} The sun's lifetime and the time for technological life are on the same timescale: $\tau_s \approx \tau_t$;
	\item\lb{C3} The lifetime of our sun is orders of magnitude smaller than the time for technological life: $\tau_s \ll \tau_t$.
\end{enumerate}
Carter ruled out \ref{C1} because technological life did not emerge much earlier than the age of the sun. He also ruled out \ref{C2} because biological and stellar evolution follow fundamentally independent processes. Therefore, Carter concluded \ref{C3} must be the case, which in turn implies that technological life is exceedingly rare. Moreover, we observe \ref{C2} only by the tautological reason that we are here to observe it, an instance of Carter's weak anthropic principle. Given Carter's elegant observation, recent literature has tended to estimate the probability of one or more major evolutionary transitions through Bayesian analyses on continuous-time Markov chains that are limited by either
\begin{enumerate}[nosep, label ={\bfseries L\arabic*}]
	\item\lb{L1} a truncated likelihood distribution $\bfP_{\rm{trunc}} = \bfP \mid_{X \in [0,\tau_\mathrm{hab}]}$, where 			$[0,\tau_\mathrm{hab}]$ is the habitable window for technological life,
	\item\lb{L2} a prior with bounded support (most often uniform or log-uniform across a finite number of orders of 					magnitude),
\end{enumerate}
or both \cite{SpiegelTurner2012, Kipping2020, SnyderEtAl2021, ChenKipping2018, LingamBalbiMahajan2023, LingamNicholsBalbi2024}.

For instance, in a pioneering paper, Spiegel and Turner modeled life emergence as a Markov chain with one transition (no-life $\to$ abiogenesis) with a likelihood that quantifies the probability of life emerging by the time of the earliest evidence, conditional on it having appeared by the latest time still compatible with the later evolution of observers (\ref{L1}). They then adopted three bounded uninformative priors: uniform, log-uniform, and inverse-uniform (\ref{L2}). Spiegel and Turner show that the Earth data alone yield only a weak Bayes factor against a very small abiogenesis rate. The posterior is therefore prior-dominated, and different bounded uninformative priors yield qualitatively different conclusions \cite{SpiegelTurner2012}.

Kipping improved Spiegel and Turner's model in two ways. First, he considered a two-transition Markov chain (no-life $\to$ abiogenesis $\to$ technological life). Second, he avoided an explicit cutoff on the rates by placing the prior on the probability of success inside the habitable window. However, limitations \ref{L1} and \ref{L2} are still present, as Kipping's likelihood is still truncated over the observed-allowed region, and even though his rate does not appear supported on a bounded space by his prior, it is normalized by measuring it in terms of the habitable window. Kipping concluded that abiogenesis might be fast, but intelligence might not be as inevitable \cite{Kipping2020}.

More recently, Snyder--Beattie et al.~considered a four-transition Markov chain (no-life $\to$ abiogenesis $\to$ eukaryogenesis $\to$ sexual reproduction $\to$ technological life), which also uses a likelihood truncated to the habitable window and returns to Spiegel and Turner's log-uniform, therefore instantiating limitations \ref{L1} and \ref{L2}. The authors conclude that intelligent life in the universe is exceptionally rare, assuming that intelligent life elsewhere requires analogous evolutionary transitions \cite{SnyderEtAl2021}.

This literature can be read as a sequence of continuous-time Markov chains of increasing length. Spiegel and Turner treat abiogenesis as a single Poisson step (a two-state chain) and infer the rate from a likelihood truncated to the observer-compatible window, using bounded uninformative priors. Kipping extends the chain by one state, inferring abiogenesis and intelligence jointly, and replaces the cutoff on $\lambda$ by a prior on the probability of success inside the habitable window $T$. Snyder-Beattie et al. lengthen the chain further to several major evolutionary transitions and return to log-uniform priors on the rates, still conditioning on completion within Earth’s lifetime. In every case, the waiting time is strictly a linear Yule process, the likelihood is truncated to a finite habitable window (Limitation \ref{L1}), and the prior is well-defined only after a finite scale is introduced (Limitation \ref{L2}). 

These estimators share the same limitations as most approaches to cosmological fine-tuning. Limitation \ref{L1} encodes the weak anthropic principle: the truncated distribution is precisely the conditional distribution of the waiting time given that technological life is observed inside the habitable window \cite{TegmarkEtAl2006, Barnes2020, Sandora2019a, Bostrom2002}. Limitation \ref{L2} is a form of the normalization problem: the priors are allowed more general shapes than uniform, yet they still require an artificial finite support in order to be proper \cite{McGrewMcGrewVestrup2001, ColyvanGarfieldPriest2005, Hossenfelder2020, Hossenfelder2021}. Therefore, inspired by recent theoretical developments in the quantification of cosmological fine-tuning \cite{DiazHossjerMarks2021, DiazHossjer2022, DiazHossjerMarks2023, DiazHossjerMathew2024, ChenDiaz2026}, we propose a method that overcomes both Limitations \ref{L1} and \ref{L2}. Specifically, spanning Carter's three regimes, but without truncating the likelihood and without placing a prior of finite support on the transition rates, we obtain upper bounds on the probability of reaching technological life inside the habitable window. 

\section{The approach}\lb{Approach}

We will determine the rarity of technological life on Earth through a Bayesian and maximum entropy (maxent) approach to METs that is not subject to limitations \ref{L1} and \ref{L2}. We do this by focusing on the family $\frakF$ of phase-type distributions. That is, for a continuous-time Markov chain $X_t$ with state space $\calX = \{0, 1, \ldots, N\}$, we model the waiting time until absorption of $X_t$, seeing the states $\calX^* \defeq \calX\setminus\{N\}$ as transient and $N$ as absorbing. To do so, let 
\begin{align}\lb{Q}
	\calQ = 
	\begin{pmatrix}
		\bfS & -\bfS \mathbf{1} \\
		\mathbf{0} & 0
	\end{pmatrix},
\end{align}
be the transition rate matrix, where $\mathbf{0}$ is a row $N$-vector of 0s, $\bfS$ is square matrix of order $N$ containing the transition rates between all transient states, and $\mathbf{1}$ is a column $N$-vector of 1s. Let the stopping time $\tau = \min\{t \ge 0 : X_t = N\}$ be the time it takes for the chain to reach the state $N$. Then $\tau \sim \mathrm{PH}(\bfa, \bfS)$ has phase-type distribution with parameters $\bfa$ and $\bfS$ if 
\begin{align}\lb{PHabs}
	\bfP(\tau > t) = \bfa e^{\bfS t}\mathbf{1}, 
\end{align}
where $\bfa = (a_0, a_1, \ldots, a_{N-1})$ is an $N$-vector containing the probability of $X_0$ in each transient state and $\exp(\bfS t)$ is the matrix exponential  \cite{AsmussenEtAl1996, Neuts1981, HobolthSiriBladt2019, HobolthEtAl2024}. 

To adapt phase-type distributions to Carter's model, let  $0 \in \calX$ represent absence of life, $N \in \calX$ represent technological life, and $x \in \calX\setminus\{0, N\}$ represent any intermediate MET $x$ under consideration. Since we are interested in the setting $X_0=0$ that starts from no life, we fix the parameter $\bfa$ to $\bfa_0 = (1, 0, \ldots, 0)$ throughout. As for the parameter $\bfS$,  we are interested in the setting where the only transitions allowed are $x\to x+1$ with rate $\lambda_x \in \bbR^+$, for every $x\in \calX^*$. Thus, we limit the matrix of transient transition rates $\bfS$ to 
\begin{align}
	\bfS_\calL = 
	\begin{pmatrix}
		-\lambda_0 	&	\lambda_0 	& 		0		& 		0		& 	\cdots	& 	0	\\
		0			& 	-\lambda_1	&	\lambda_1		&		0		& 	\cdots	& 	0	\\
		0			&		0		&	-\lambda_2	&	\lambda_2		& 	\cdots	& 	0	\\
		\vdots		&	\vdots		&	\vdots		&	\vdots		&	\vdots	&	\vdots	\\
		0			&		0		&	0			&		0		&	0		&	-\lambda_{N-1}
	\end{pmatrix},
\end{align}
where $\calL \defeq (\lambda_0, \lambda_1, \ldots, \lambda_{N-1})$ is an $N$-vector of positive components. Since the initial distribution of the chain is fixed to $\bfa_0$ and transient transitions are limited to $\bfS_\calL$, the stopping time $\tau$ has a hypoexponential distribution, and we denote it by $\tau \sim {\rm PH}\left(\bfS_\calL \right)$.

Define $\sfT$ as the event ``We observe technological life on Earth.'' For a parameter $t$, let $\bfQ\giventhat{\sfT}{t}$ be a model that gives the probability of $\sfT$. The probability of $\sfT$ is obtained by regarding $t$ as an observation of $\tau \sim \mathrm{PH} \left(\bfS_\calL \right)$ and averaging $\bfQ\giventhat{\sfT}{t}$ with respect to $t$:
\begin{align}\lb{Tuning}
	\bfQ(\sfT; \bfS_\calL) = \int \bfQ\giventhat{\sfT}{t} \d \bfP(t; \bfS_\calL)
\end{align}
If $\sfT$ coincides with the habitable window for technological life $\ell \defeq [a,b]$, then 
\begin{align}\lb{Exact}
	\bfQ\giventhat{\sfT}{t} = \bb1_\ell(t), 
\end{align}	
and \eqref{Tuning} becomes
\begin{align}\lb{Tuning2}
\begin{aligned}
	\bfQ(\sfT; \bfS_\calL) = \bfP(\ell; \bfS_\calL) &= \bfa_0 \left( e^{\bfS_\calL a} - e^{\bfS_\calL b} \right) \mathbf{1} 
						= \sum_{j=0}^{N-1} \left[\left(e^{\bfS_\calL a}\right)_{1j} - \left(e^{\bfS_\calL b}\right)_{1j}\right],
\end{aligned}
\end{align} 
where $\left(e^{\bfS_\calL t}\right)_{1j}$ corresponds to the $j$-th component of the first row of the matrix $e^{\bfS_\calL t}$. 
Notice that $\sfT$ is well-defined even if we, as observers, do not know $\ell$, or know it only through experiments or research that determined its range.

Finally, we define general rate-interval families. For any $0 \le \lambda_l < \lambda_u \le \infty$, let
\begin{align} \lb{FrakFGen}
  \frakF_N^{\lambda_l, \lambda_u}\defeq 
  	\left\{{\rm PH}(\bfS_\calL): \lambda_l \le \lambda_x \le \lambda_u
     		\text{ for all } x \in \calX^* \right\},
\end{align}
with worst-case absorption probability
\begin{align}\lb{TuningP}
 	\bfP_N^{\lambda_l, \lambda_u}(\ell) \defeq \sup_{\bfP \in \frakF_N^{\lambda_l, \lambda_u}} \bfP\left(\ell; \bfS_\calL\right).
\end{align}

Then, the event $\{\tau \in \ell\}$ is rare for the family $\frakF_N^{\lambda_l, \lambda_u}$ if 
\begin{align}\lb{rarity}
	\bfP_N^{\lambda_l, \lambda_u}(\ell) \ll 1.  
\end{align}

We now prove that the probability in \eqref{TuningP} is upper-bounded by the difference of two Gamma survival functions.

\begin{theorem}\lb{MaxP}
	Let $\ell = [a, b]$ with $0 < a < b < \infty$, and let $0 \le \lambda_l < \lambda_u \le \infty$. Let $Z_l \sim \Gamma(N, \lambda_l)$ and $Z_u \sim \Gamma(N, \lambda_u)$. Then
\begin{align}\lb{eq:interval-bound}
 	\bfP_N^{\lambda_l, \lambda_u}(\ell) \le S_{Z_l}(a) - S_{Z_u}(b),
\end{align}
where $S_Z(t) \defeq \bfP_Z(Z >t)$ is the survival function of $Z$, with the conventions $S_{Z_l}(a) \defeq1$ for $\lambda_l=0$ and $S_{Z_u}(b) \defeq 0$ for $\lambda_u = \infty$.
\end{theorem}

\subsection{Solution of limitations}

We claim that this approach solves limitations \ref{L1} and \ref{L2} when applied to Carter's model with known data. 

To see this for limitation \ref{L2}, notice that its main motivation is that it respects Bernoulli's principle of insufficient reason (PoIR), according to which we should select a uniform distribution if there is no reason to think otherwise \cite{Bernoulli1713}. Jaynes asserts that the maxent principle generalizes the PoIR ``for the positive reason that [the maxent distribution] is uniquely determined as the one which is maximally noncommittal with regard to missing information, instead of the negative one that there was no reason to think otherwise'' \cite{Jaynes1957a}. However, each phase-type distribution in \eqref{FrakFGen} with transient transition rates $\lambda_x$ is the maxent distribution among all distributions of waiting times to absorption for which the only allowed trajectories are $x\to x+1$ with mean $\lambda_x^{-1}$. Therefore, limitation \ref{L2} is overcome by the selection of the maximally noncommittal family $\frakF_N^{\lambda_l, \lambda_u}$ of priors over half-infinite rate domains. 

As for limitation \ref{L1}, it is also overcome because we do not consider either an individual distribution based on our observation of $\tau$ (which would revert to taking $\tau\sim\bfP_{\rm{trunc}}$) or an estimate of the prior hyperparameters based on the single observation of $\tau$. Instead, \eqref{TuningP} was obtained through maximization over the whole family $\frakF_N^{\lambda_l, \lambda_u}$, or equivalently, through maximization over the hyperparameter space of the phase-type distributions in $\frakF_N^{\lambda_l, \lambda_u}$. This implies that if the true parameter is $\bfS_{\calL_0}$, $\rm{PH}(\bfS_{\calL_0}) \in \frakF_N^{\lambda_l, \lambda_u}$, and $\bfP_N^{\lambda_l, \lambda_u}(\ell) \ll 1$, then technological life in the habitable window $\ell$ is exceedingly rare. On the other hand, if $\bfP_N^{\lambda_l, \lambda_u}(\ell) \gg 0$, the criterion is inconclusive as a high value of $\bfP_N^{\lambda_l, \lambda_u}(\ell)$ does not preclude a low value of $\bfP(\ell; \bfS_{\calL_0})$.

\section{Scenario \ref{C3}}\lb{Sc3}

We start our analysis considering METs whose occurrence is slower than the Sun's main-sequence lifetime. To do so, for $k \in \bbZ^-\cup\{0\}$, we take $\lambda_l = 0$ and $\lambda_u = \lambda_k \defeq10^k\tau_s^{-1} $ in \eqref{FrakFGen}, obtaining the family
\begin{align}\lb{FrakF}
	\frakF_{k,N}^\lambda \defeq \left\{\mathrm{PH}(\bfS_\calL) : \lambda_x \le \lambda_k \mathrm{\ for \ } x\in \calX^*\right\},
\end{align}
as the class of hypoexponential distributions $\mathrm{PH}(\bfS_\calL)$ with rates bounded above by $\lambda_k$. The estimator in \eqref{TuningP} of the event $\{\tau \in \ell\}$ is then renamed as 
\begin{align}\lb{Tuning3}
	\bfP_{k,N}^\lambda(\ell) \defeq \sup_{\bfP \in \frakF_{k,N}^\lambda} \bfP(\ell; \bfS_\calL).
\end{align}

\begin{theorem}\lb{MaxPC3}
	Let $\ell = [a, b]$, where $0 \le a < b < \infty$, and assume the bounding rate $\lambda$ satisfies $ae^{\lambda(b-a)} \le b$. If $Z\sim\Gamma\left(N,\lambda\right)$, then
	\begin{align*}
		\bfP_{k,N}^\lambda(\ell) = \bfP_Z(\ell).
	\end{align*}
\end{theorem}

To apply this formalism to concrete values, let's measure time in units of billions of years (Gyr) with $t=0$ as the Earth's origin. Then, for the habitable window $\ell = [a,b]$, take $b \approx 5.5$, which corresponds to the time at which the increasing luminosity of the Sun will make complex eukaryotic life impossible \cite{CaldeiraKasting1992}. Take $a\approx 3.8$, which corresponds to the time when the ozone layer thickens to levels that protect advanced life from UV radiation \cite{CatlingClaire2005, CatlingZahnle2020}.  Finally, we take $\tau_s \approx 10$ \cite{GoldsmithOwen2001, Lineweaver2022, SnyderEtAl2021}, which implies that each family $\frakF_{k,N}^\lambda$ has its bounding rate given by $\lambda_k = 10^{k-1}$, in orders of magnitude of the sun's lifetime. Under these conditions, Theorem \ref{FTMET} shows that the estimator $\bfP_{k, N}^\lambda(\ell)$ is exponentially small in $N$ and $k$.

\begin{table}[t]
\centering
\caption{Pure-forward probabilities $\bfP_{k,N}^\lambda(\ell)$ for $\ell = [3.8, 5.5]$~Gyr, for $\lambda_k = 10^{k-1}\text{ Gyr}^{-1}$ and $k = -4, \ldots, 0$ (scenarios \ref{C3} and \ref{C2}).}\lb{Forward}
\begin{tabular}{cccccc}
\toprule
$N$ & $k = -4$ & $k = -3$ & $k = -2$ & $k = -1$ & $k = 0$ \\
\midrule
1 & $1.70 e$-$5$  	& $1.70 e$-$4$  	& $1.69 e$-$3$  	& $1.62 e$-$2$  	& $1.07 e$-$1$ \\
2 & $7.90 e$-$10$ 	& $7.90 e$-$8$  	& $7.87 e$-$6$  	& $7.54 e$-$4$  	& $4.95 e$-$2$ \\
3 & $1.86 e$-$14$ 	& $1.86 e$-$11$ 	& $1.85 e$-$8$  	& $1.77 e$-$5$  	& $1.16 e$-$2$ \\
4 & $2.94 e$-$19$ 	& $2.94 e$-$15$ 	& $2.93 e$-$11$ 	& $2.81 e$-$7$  	& $1.82 e$-$3$ \\
5 & $3.53 e$-$24$ 	& $3.53 e$-$19$ 	& $3.52 e$-$14$ 	& $3.37 e$-$9$  	& $2.18 e$-$4$ \\
6 & $3.43 e$-$29$ 	& $3.42 e$-$23$ 	& $3.41 e$-$17$ 	& $3.26 e$-$11$ 	& $2.10 e$-$5$ \\
\bottomrule
\end{tabular}
\end{table}

\begin{theorem}\lb{FTMET}
	The waiting time to technological life satisfies that, for all $k \le 0$, $\bfP_{k, N}^\lambda(\ell) < \delta \ll 1$, where $\delta=\delta(k, N)= O\left(\lambda_k^N\right) = O\left(10^{N(k-1)}\right)$.
\end{theorem}

Table \ref{Forward} obtains $\bfP_{k,N}^\lambda(\ell)$ for some values of $k\le0$. Following the literature, it considers a number of METs ranging from 1 to 6 \cite{SpiegelTurner2012, Kipping2020, SnyderEtAl2021, Lineweaver2022, Carter2008}. These values are depicted in Figure \ref{Fig1}, where it can be seen that each curve follows an approximately linear trend of slope $N$ for $k \le -1$ (with a slight downward bend at $k = 0$, since $\lambda_0 z$ is no longer negligible in the Erlang density factor $e^{-\lambda_0 z}$).

\subsection{Extinctions}\lb{Extinct}

The model thus far considered does not account for extinctions. However, just like anthropic bias overestimates the rates of forward moves, it also underestimates the rates of backward moves, which come to represent catastrophes \cite{Snyder2019}. 
For instance, cosmic sterilization ($x \to 0$, for every intermediate MET $x \in \{1, \ldots, N-1 \}$) has been estimated to occur with rate $\mu_{x0}$ at least one in a billion years with $99.9\%$ confidence \cite{TegmarkBostrom2005}. Values 5, 20, and 100 for backward transition rates have also been considered \cite{SnyderBonsall2022}. To include them, we introduce the more general family of phase-type distributions $\frakF_{k, N}^{\lambda,\mu}$ which allows extinctions ($x \to y$, for $y<x$) with rate $\mu_{xy}$, for all nonzero transient METs $x \in \calX^*\setminus\{0\}$. This is still a maxent family of waiting times over all possible distributions with total reverse rate $\mu_x = \mu_{x0}+ \cdots + \mu_{x,x-1}$ for all nonnull transient states and upward moves restricted to $x\to x+1$ with rates given by $\lambda_x$. Thus, updating the approach in Section \ref{Approach} to the family $\frakF_{k, N}^{\lambda,\mu}$ still overcomes the normalization problem of limitation \ref{L2}. As before, limitation \ref{L1} is overcome by maximizing the probability of obtaining life in the habitable window $\ell$ over all members of $\frakF_{k, N}^{\lambda,\mu}$. Such a maximizer is denoted by $\bfP_{k, N}^{\lambda,\mu}(\ell)$, and it is the new estimator for the rarity of technological life based on the family $\frakF_{k, N}^{\lambda,\mu}$.

\begin{figure}[t]
\centering
\begin{tikzpicture}
\begin{axis}[
    width=0.95\linewidth,
    height=6.2cm,
    xlabel={\small $k$},
    ylabel={\small $\log_{10} \bfP_{k,N}^\lambda(\ell)$},
    xmin=-4.3, xmax=0.3,
    ymin=-31, ymax=1,
    xtick={-4,-3,-2,-1,0},
    ytick={0,-10,-20,-30},
    grid=major,
    grid style={dashed, gray!30},
    tick align=inside,
    legend pos=south east,
    legend style={
        font=\footnotesize,
        fill=white,
        fill opacity=0.9,
        draw=black!60,
        cells={anchor=west}
    },
    every axis plot/.append style={thick, mark size=2.2pt}
]

\addplot[color=blue!80!black, mark=*] coordinates {
    (-4, -4.7696)
    (-3, -3.7698)
    (-2, -2.7716)
    (-1, -1.7897)
    ( 0, -0.9710)
};
\addlegendentry{$N = 1$}

\addplot[color=red!80!black, mark=square*] coordinates {
    (-4, -9.1021)
    (-3, -7.1023)
    (-2, -5.1041)
    (-1, -3.1225)
    ( 0, -1.3058)
};
\addlegendentry{$N = 2$}

\addplot[color=brown!80!black, mark=otimes*] coordinates {
    (-4, -13.7309)
    (-3, -10.7311)
    (-2, -7.7329)
    (-1, -4.7515)
    ( 0, -1.9368)
};
\addlegendentry{$N = 3$}

\addplot[color=black, mark=star, mark size=2.6pt] coordinates {
    (-4, -18.5311)
    (-3, -14.5313)
    (-2, -10.5332)
    (-1, -6.5519)
    ( 0, -2.7391)
};
\addlegendentry{$N = 4$}

\addplot[color=teal!80!black, mark=diamond*, mark size=2.6pt] coordinates {
    (-4, -23.4518)
    (-3, -18.4520)
    (-2, -13.4539)
    (-1, -8.4728)
    ( 0, -3.6618)
};
\addlegendentry{$N = 5$}

\addplot[color=purple!85!black, mark=triangle*, mark options={solid}, mark size=2.5pt] coordinates {
    (-4, -28.4652)
    (-3, -22.4654)
    (-2, -16.4673)
    (-1, -10.4864)
    ( 0, -4.6772)
};
\addlegendentry{$N = 6$}

\end{axis}
\end{tikzpicture}
\caption{Log-scale plot of the exact pure-forward upper bounds $\bfP_{k,N}^\lambda(\ell)$ on $\ell = [3.8, 5.5]$~Gyr for $N = 1, \ldots, 6$ and $k = -4, -3, \ldots, 0$.}
\lb{Fig1}
\end{figure}
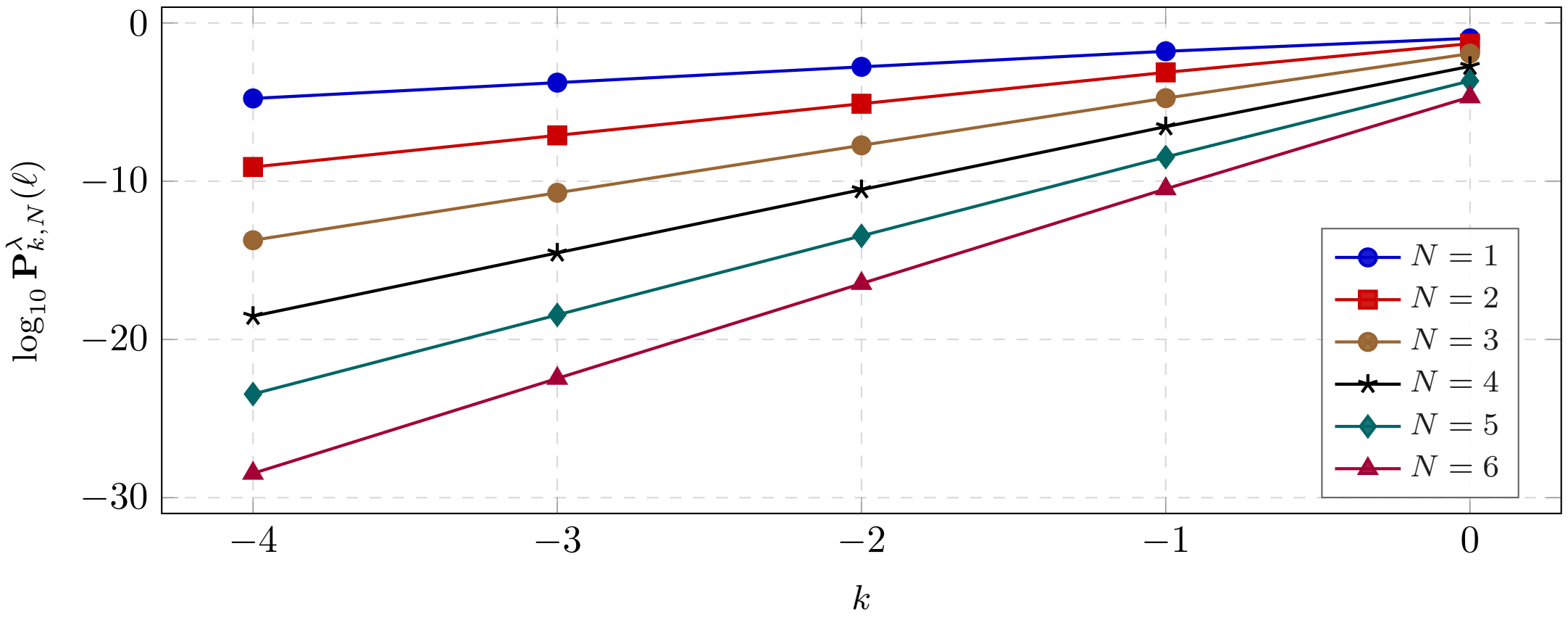

\begin{table}[t]
\centering
\caption{Exact phase-type absorption probabilities $\bfP(\tau \in \ell)$ on the habitable window $\ell = [3.8, 5.5]$ for constant forward rate $\lambda_k = 10^{k-1}$ and constant nearest-neighbor reverse rate $\mu_{x,x-1} = \mu$ ($x = 1, \ldots, N-1$). }
\label{Tab2}
\setlength{\tabcolsep}{3.5pt}
\begin{tabular}{cccccc}
\hline
$N$ & $k$ & $\mu = 1$ & $\mu = 5$ & $\mu = 20$ & $\mu = 100$ \\
\hline
2 & $-1$ & $1.65 e$-$4$  	& $3.39 e$-$5$  & $8.49 e$-$6$  	& $1.70 e$-$6$ \\
2 & $-2$ & $1.68 e$-$6$  	& $3.40 e$-$7$  & $8.50 e$-$8$  	& $1.70 e$-$8$ \\
2 & $-3$ & $1.68 e$-$8$ 	& $3.40 e$-$9$  & $8.50 e$-$10$ 	& $1.70 e$-$10$ \\
\hline
3 & $-1$ & $1.57 e$-$6$  	& $6.77 e$-$8$  	& $4.25 e$-$9$  & $1.70 e$-$10$ \\
3 & $-2$ & $1.60 e$-$9$  	& $6.80 e$-$11$ 	& $4.25 e$-$12$ & $1.70 e$-$13$ \\
3 & $-3$ & $1.60 e$-$12$ & $6.80 e$-$14$ 	& $4.25 e$-$15$ & $1.70 e$-$16$ \\
\hline
4 & $-1$ & $1.39 e$-$8$  & $1.35 e$-$10$ & $2.12 e$-$12$ & $1.70 e$-$14$ \\
4 & $-2$ & $1.42 e$-$12$ & $1.36 e$-$14$ & $2.12 e$-$16$ & $1.70 e$-$18$ \\
4 & $-3$ & $1.42 e$-$16$ & $1.36 e$-$18$ & $2.12 e$-$20$ & $1.70 e$-$22$ \\
\hline
5 & $-1$ & $1.12 e$-$10$ & $2.71 e$-$13$ & $1.06 e$-$15$ & $1.70 e$-$18$ \\
5 & $-2$ & $1.15 e$-$15$ & $2.72 e$-$18$ & $1.06 e$-$20$ & $1.70 e$-$23$ \\
5 & $-3$ & $1.15 e$-$20$ & $2.72 e$-$23$ & $1.06 e$-$25$ & $1.70 e$-$28$ \\
\hline
6 & $-1$ & $8.19 e$-$13$ & $5.42 e$-$16$ & $5.31 e$-$19$ & $1.70 e$-$22$ \\
6 & $-2$ & $8.36 e$-$19$ & $5.44 e$-$22$ & $5.31 e$-$25$ & $1.70 e$-$28$ \\
6 & $-3$ & $8.38 e$-$25$ & $5.44 e$-$28$ & $5.31 e$-$31$ & $1.70 e$-$34$ \\
\hline
\end{tabular}
\end{table}

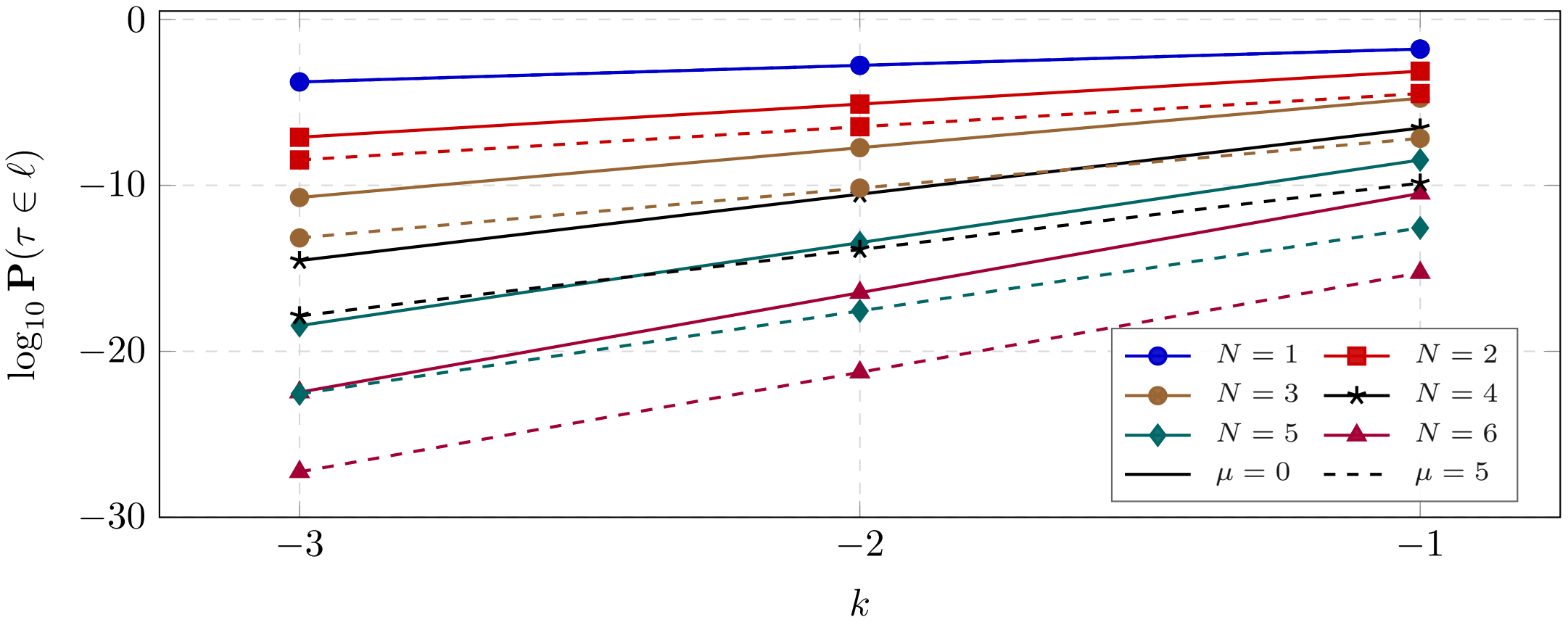
\begin{figure}[t]
\centering
\begin{tikzpicture}
\begin{axis}[
    width=0.95\linewidth,
    height=6.2cm,
    xlabel={$k$},
    ylabel={$\log_{10} \bfP(\tau \in \ell)$},
    xmin=-3.25, xmax=-0.75,
    ymin=-30, ymax=0.5,
    xtick={-3,-2,-1},
    ytick={0,-10,-20,-30},
    grid=major,
    grid style={dashed, gray!30},
    tick align=inside,
    legend pos=south east,
    legend columns=2,
    legend style={
        font=\scriptsize,
        fill=white,
        fill opacity=0.92,
        draw=black!60,
        column sep=4pt,
        cells={anchor=west}
    },
    every axis plot/.append style={thick, mark size=2.1pt}
]

\addplot[color=blue!80!black, mark=*] coordinates {
    (-3, -3.7698) (-2, -2.7716) (-1, -1.7897)
};
\addlegendentry{$N = 1$}

\addplot[color=red!80!black, mark=square*] coordinates {
    (-3, -7.1023) (-2, -5.1041) (-1, -3.1225)
};
\addlegendentry{$N = 2$}

\addplot[color=brown!80!black, mark=otimes*] coordinates {
    (-3, -10.7311) (-2, -7.7329) (-1, -4.7515)
};
\addlegendentry{$N = 3$}

\addplot[color=black, mark=star, mark size=2.5pt] coordinates {
    (-3, -14.5313) (-2, -10.5332) (-1, -6.5519)
};
\addlegendentry{$N = 4$}

\addplot[color=teal!80!black, mark=diamond*, mark size=2.5pt] coordinates {
    (-3, -18.4520) (-2, -13.4539) (-1, -8.4728)
};
\addlegendentry{$N = 5$}

\addplot[color=purple!85!black, mark=triangle*, mark size=2.4pt] coordinates {
    (-3, -22.4654) (-2, -16.4673) (-1, -10.4864)
};
\addlegendentry{$N = 6$}

\addlegendimage{black, solid, thick}
\addlegendentry{$\mu = 0$}
\addlegendimage{black, dashed, thick}
\addlegendentry{$\mu = 5$}

\addplot[color=blue!80!black, dashed, mark=*, mark options={solid}, forget plot] coordinates {
    (-3, -3.7698) (-2, -2.7716) (-1, -1.7897)
};

\addplot[color=red!80!black, dashed, mark=square*, mark options={solid}, forget plot] coordinates {
    (-3, -8.4685) (-2, -6.4687) (-1, -4.4703)
};

\addplot[color=brown!80!black, dashed, mark=otimes*, mark options={solid}, forget plot] coordinates {
    (-3, -13.1675) (-2, -10.1677) (-1, -7.1692)
};

\addplot[color=black, dashed, mark=star, mark size=2.5pt, mark options={solid}, forget plot] coordinates {
    (-3, -17.8665) (-2, -13.8666) (-1, -9.8682)
};

\addplot[color=teal!80!black, dashed, mark=diamond*, mark size=2.5pt, mark options={solid}, forget plot] coordinates {
    (-3, -22.5654) (-2, -17.5656) (-1, -12.5672)
};

\addplot[color=purple!85!black, dashed, mark=triangle*, mark size=2.4pt, mark options={solid}, forget plot] coordinates {
    (-3, -27.2644) (-2, -21.2646) (-1, -15.2661)
};

\end{axis}
\end{tikzpicture}
\caption{Log-scale phase-type absorption probabilities $\bfP(\tau \in \ell)$ on $\ell = [3.8, 5.5]$ for constant forward rate $\lambda_k = 10^{k-1}$ and constant nearest-neighbor reverse rate $\mu_{x,x-1} = \mu$. Solid curves: $\mu = 0$ (Table \ref{Forward}); dashed curves: $\mu = 5$ (Table \ref{Tab2}).}
\label{Fig2}
\end{figure}

Theorem \ref{FTPH}.1 below proves that if backward transitions are not lower bounded by any positive number $\mu$,  its corresponding estimator retains the same asymptotic order $O\left(10^{N(k-1)}\right)$ as $\bfP_{k, N}^\lambda(\ell)$ in \eqref{Tuning3}. However, despite $\bfP_{k, N}^{\lambda,\mu}(\ell)$ and $\bfP_{k, N}^\lambda(\ell)$ having the same {\it asymptotic} behavior, the actual probabilities applied to data with and without backward transitions can be markedly different. Accordingly, Table \ref{Tab2} and Figure \ref{Fig2} explore the behavior of the chain for different values of $\mu_i$ in the setting of Theorem \ref{FTPH}.1 (notice that the column $\mu=0$ and the rows $N=1$ are omitted, since their information is directly available from Table \ref{Forward}). For $N = 1$, the two curves coincide because no intermediate states exist. For $N \ge 2$, the vertical offset illustrates the prefactor reduction from catastrophes, while the shared slope $N$ within each color confirms that the asymptotic order $O(10^{N(k-1)})$ in $k$ is unchanged (Theorem \ref{FTPH}.1).

On the other hand, Theorem \ref{FTPH}.2 shows that if $n$ backward transitions $\mu_x$ are lower bounded by $\lambda_k^{-1}$, then the upper bound $\bfP_{k, N}^{\lambda,\mu}(\ell)$ becomes of order $\lambda_k^{N+n}$. 

\begin{theorem}\lb{FTPH}
	Assume $k \le 0$. Then,
	\begin{enumerate} 
		\item for any fixed $\mu \ge 0$, $\bfP_{k,N}^{\lambda,\mu}(\ell) = O\left(10^{N(k-1)}\right)$;
		\item if at least $n \le N-1$ reverse rates satisfy $\mu_{x,x-1} \ge 10^{-(k-1)}$, whereas $\mu_{x,y} \ge 0$ for all other backward transitions ($y < x-1$), then
			\begin{align*}
				\bfP_{k,N}^{\lambda,\mu}(\ell) = O\left(\lambda_k^{N+n}\right) = O\left(10^{(N+n)(k-1)}\right).
			\end{align*}
	\end{enumerate}
\end{theorem}

Heuristically, to prove Theorem \ref{FTPH}.2, observe that $N-n$ states are not required to satisfy the severe-extinction bound, moving forward at rate $\le \lambda= 10^{k-1}$. Each of the remaining $n$ terms has probability of moving forward bounded by $\lambda/(\lambda+1/\lambda) = O\left(\lambda^2\right)$. Therefore,
\begin{align*}
	\bfP_{k,N}^{\lambda, \mu}(\ell) = O\left(\lambda^{(N-n)+2n}\right)
\end{align*} 

\section{Scenario \ref{C1}}\lb{Sc1}

Thus far, our analysis of $\frakF_{k, N}^\lambda$ and $\frakF_{k, N}^{\lambda,\mu}$ has been restricted to $k \le 0$, because faster rates violate the conditions of the results of Section \ref{Sc3} for the habitable window of technological life. More fundamentally, imposing only an upper bound $\lambda_x \le \lambda_k$ for $k \ge 1$ does not isolate Carter's scenario \ref{C1}, since it pools fast, intermediate, and slow transition rates inside the same family. To formalize scenario \ref{C1} within the same maximum-entropy phase-type framework without reintroducing truncated likelihoods \ref{L1} or bounded priors \ref{L2}, for $k >0$, we define the \emph{dual fast-rate family} $\widetilde\frakF_{k,N}^\lambda \defeq \frakF_N^{\lambda_k, \infty}$, obtained by taking $\lambda_u = \infty$ and $\lambda_l = \lambda_k$ in \eqref{FrakFGen}. The corresponding supremum probability is denoted by $\widetilde\bfP_{k, N}^\lambda(\ell)$. Like $\frakF_{k, N}^\lambda$, the dual family $\widetilde\frakF_{k, N}^\lambda$ spans a half-infinite rate domain with no artificial upper cutoff and accommodates arbitrary heterogeneous combinations of fast transitions above $\lambda_k$.

\begin{corollary}\lb{Th4}
	Let $\ell = [a, b]$ with $0 < a < b < \infty$. For the dual fast-rate family $\widetilde\frakF_{k,N}^\lambda$ with $\lambda_k = 10^{k-1}$ ($k \ge 1$) and $Z_k \sim \Gamma(N, \lambda_k)$,
\begin{align}\label{DualBound}
\begin{aligned}
	\widetilde\bfP_{k,N}^{\lambda}(\ell) \le S_{Z_k}(a) &= e^{-a\lambda_k}\sum_{i=0}^{N-1}\frac{(a\lambda_k)^i}{i!} = O\left(\lambda_k^{N-1}e^{-a\lambda_k}\right).
\end{aligned}
\end{align}
\end{corollary}

Corollary \ref{Th4} establishes the exact dual of Theorem \ref{FTMET}. When $k < 0$, forward rates are too slow and absorption misses $\ell$ on the right limit ($\tau > 5.5$), yielding exponential decay $O\left(10^{N(k-1)}\right)$ in $k$ and $N$. When $k \ge 2$, forward rates are too fast and absorption almost surely misses $\ell$ on the left ($\tau < 3.8$), yielding doubly exponential decay $O\left(\lambda_k^{N-1} e^{-3.8\lambda_k}\right)$ in $k$.  

Physically, the left-tail bound $\widetilde\bfP_{k,N}^\lambda(\ell) \ll 1$ carries a dual interpretation depending on the role of $a = 3.8$. When $\ell = [a, b]$ represents a strict habitability window ($\bfQ\giventhat*{T}{t} = \bb1_{\ell}(t)$), missing $\ell$ on the left certifies rarity inside $\ell$. Alternatively, under Carter's original observational reading, in which technological life could have persisted had it emerged before $3.8$~Gyr \cite{Carter1983}, the same bound shows that our observed arrival in $\ell$ is astronomically late, empirically disfavoring \ref{C1}.

Table~\ref{Tab3} evaluates \eqref{eq:interval-bound} on $\ell = [3.8, 5.5]$ across the crossover band $\left[\lambda_0, \lambda_1\right] = [0.1, 1]$ and the dual \ref{C1} families $\widetilde\frakF_{k,N}^\lambda$ ($k = 1, 2, 3$), separating two regimes cleanly. For every \ref{C1} order such that $k \ge 2$ ($\lambda_x \ge 10$), the upper bound $S_{Z_k}(3.8)$ is at most $2.38 \times 10^{-11}$ for all $N = 1, \ldots, 6$, and falls below $10^{-154}$ at $k = 3$; therefore, the condition for rarity in \eqref{rarity} is decisively met. 

Two modeling boundaries govern Corollary \ref{Th4}. First, bounding arrival in $\ell$ by $\bfP(\tau \ge a)$ treats $\tau$ as an endogenous evolutionary waiting time under Carter's time-homogeneous hard-steps model; if $a = 3.8$ instead acts as an
exogenous geochemical gate that halts transition $N-1 \to N$ until ozone thickening, then transition rates become time-inhomogeneous, departing from Carter's hard-steps model \cite{MillsEtAl2025}. 

Second, unlike scenario \ref{C3} (where backward transitions only lower absorption probabilities), sufficiently severe catastrophes ($\mu \gtrsim \lambda_k$) under \ref{C1} can delay rapid absorption back into $\ell$---a neocatastrophism mechanism in which successful lineages sprint across intermediate stages between setbacks \cite{SnyderBonsall2022}. Corollary \ref{Th4} therefore applies to pure-forward dynamics (or the weak-extinction regime $\mu \ll \lambda_k$). Empirically, however, rescuing a genuine \ref{C1} regime ($\lambda_x \ge 10$) for $a = 3.8$ via resets would require dozens to hundreds of biosphere-resetting catastrophes ($\mu \ge 10\text{--}100$) capable of repeatedly erasing intermediate METs before their final emergence. While early Archean microbial resets might leave faint traces, repeated aborted emergences and global erasures of later METs (such as eukaryogenesis or complex multicellularity) lack geological or fossil-record evidence, and none of Earth's Phanerozoic mass extinctions reversed an established MET \cite{RaupSepkoski1982, Jablonski2001}.

Finally, if a heterogeneous rate vector combines $N - M$ fast steps ($\lambda_x \gg \tau_s^{-1}$) with $M$ slow steps ($\lambda_x \le \lambda_k$, $k \le 0$), the fast transitions contribute negligible waiting time, and the chain reduces effectively to an $M$-step \ref{C3} process governed by Theorem \ref{FTMET}.

\begin{table}[t]
\centering
\caption{Rarity estimator of the probability of completing $N$ major evolutionary transitions inside $\ell = [3.8, 5.5]$ for the total-time \ref{C2} crossover band $[\lambda_0, \lambda_1] = [0.1, 1]$ and the dual \ref{C1} families $\widetilde\frakF_{k,N}^\lambda$, for $k = 1, 2, 3$.}
\label{Tab3}
\setlength{\tabcolsep}{3.5pt}
\begin{tabular}{ccccc}
\toprule
$N$ & $\lambda_x \in [0.1, 1]$ & $k = 1$ ($\lambda_x \ge 1$) & $k = 2$ ($\lambda_x \ge 10$) & $k = 3$ ($\lambda_x \ge 100$) \\
\midrule
1 & $0.680$ & $2.24 \times 10^{-2}$ & $3.14 \times 10^{-17}$ & $9.29 \times 10^{-166}$ \\
2 & $0.917$ & $1.07 \times 10^{-1}$ & $1.22 \times 10^{-15}$ & $3.54 \times 10^{-163}$ \\
3 & $0.905$ & $2.69 \times 10^{-1}$ & $2.39 \times 10^{-14}$ & $6.74 \times 10^{-161}$ \\
4 & $0.798$ & $4.73 \times 10^{-1}$ & $3.11 \times 10^{-13}$ & $8.57 \times 10^{-159}$ \\
5 & $0.642$ & $6.68 \times 10^{-1}$ & $3.04 \times 10^{-12}$ & $8.16 \times 10^{-157}$ \\
6 & $0.471$ & $8.16 \times 10^{-1}$ & $2.38 \times 10^{-11}$ & $6.22 \times 10^{-155}$ \\
\bottomrule
\end{tabular}
\end{table}

\section{Scenario \ref{C2}}\lb{Sc2}

Because Theorem \ref{MaxPC3} and Corollary \ref{Th4} constrain the rate axis from opposite sides, scenario \ref{C2} ($\tau_t \approx \tau_s$) is characterized more sharply than either tail alone. Specifically, our results separate \ref{C2} into two sub-regimes depending on whether timescale parity holds \emph{per transition} or for the \emph{total} waiting time across all $N$ steps.

\subsection{Per-step timescale parity}
When $k = 0$, each individual transition satisfies $\lambda_x^{-1} \ge \lambda_0^{-1} = \tau_s$, and Theorem \ref{MaxPC3} holds because $a e^{\lambda_0(b-a)} \approx 4.50 \le 5.5$. In fact, Theorem \ref{MaxPC3} holds all the way up to the exact threshold
$\lambda_\mathrm{crit} \defeq \ln(b/a)/(b-a) \approx 0.2175$ (mean step time $4.60$~Gyr). Because cumulative expected time scales as $\bfE\tau \ge N/\lambda_0$, {\it per-step} parity already yields {\it technological life} rarity at moderate step counts. Indeed, as Table \ref{Forward} shows, $\bfP_{0, N}^\lambda(\ell)$ drops to $1.82 \times 10^{-3}$ at $N = 4$, $2.18 \times 10^{-4}$ at $N = 5$, and $2.10 \times 10^{-5}$ at $N = 6$. In fact, even at $\lambda_{\mathrm{crit}}$, $\bfP_N^{0, \lambda_{\mathrm{crit}}}(\ell)$ remains $6.02 \times 10^{-3}$ at $N = 5$ and $1.26 \times 10^{-3}$ at $N = 6$.

\subsection{Total-time crossover}
Genuine \ref{C2} in Carter's original sense, where cumulative evolutionary time matches the solar lifetime ($\tau_t = \bfE\tau \sim \tau_s$), lies inside the intermediate band $\lambda_x \in [\lambda_0, \lambda_1] = [0.1, 1]$ (and extends to $\widetilde\frakF_{1, N}^\lambda$ at $N \ge 3$, where $\lambda_1 = 1$ gives $\bfE\tau = N\text{ Gyr} \sim \tau_s$). Theorem \ref{MaxP} and Corollary \ref{Th4} pinch this crossover corridor from above, as shown in Table \ref{Tab3} for $N = 1, \ldots, 6$, the upper bound $S_{Z_0}(3.8) - S_{Z_1}(5.5)$ stays $O(1)$ ($0.471$--$0.917$), while stepping one order higher to $k = 2$ ($\lambda_x \ge 10$) collapses the bound below
$2.38 \times 10^{-11}$. Meanwhile, evaluating the optimal Gamma distribution inside $[0.1, 1]$ provides explicit lower bounds on $\bfP_N^{0.1,1}(\ell)$ (e.g., $0.287 \le \bfP_6^{0.1,1}(\ell) \le 0.471$ at $N = 6$).

Two nuances clarify the behavior inside this \ref{C2} band. First, because \eqref{rarity} is a sufficient rather than necessary condition for rarity, these $O(1)$ bounds render the framework formally inconclusive for total-time \ref{C2} at $N \le 6$: they
neither certify rarity nor support commonness. Indeed, exact total-time parity ($\lambda_x = N/\tau_s = N/10$) yields only
$\bfP(\tau \in \ell) \in [0.088, 0.124]$ across $N = 1, \ldots, 6$, peaking at $N = 2$ and declining toward $0$ as $N$ grows, since
$\Var(\tau) = 100/N \to 0$ concentrates $\tau$ around $10 > 5.5$. Likewise, the Gamma distribution $\Gamma(N, \lambda_{\mathrm{opt}})$ that maximizes $\bfP(Z \in \ell)$ over $\lambda \in [0.1, 1]$ ($\lambda_{\mathrm{opt}} = \min\{1, N\lambda_{\rm crit}\}$) attains at most $0.135$--$0.310$ for $N = 1, \ldots, 6$ (and the unconstrained Gamma optimum $\lambda^* = N\lambda_{\rm crit}$ reaches at most $0.345$ at $N = 6$). However, even these best-case homogeneous rates inside \ref{C2} keep $\bfP(\tau \in \ell)$ far too small to support the opposite claim that technological life is common or inevitable.

Second, within the fixed band $\lambda_x \in [0.1, 1]$, increasing $N$ far beyond $6$ pushes even the fastest allowed process ($\lambda_x = 1$, $\bfE\tau = N$) past $b = 5.5$: the Theorem \ref{MaxP} upper bound drops from $0.471$ at $N = 6$ to $5.38 \times 10^{-2}$ at $N = 10$, $5.99 \times 10^{-4}$ at $N = 15$, and $1.45 \times 10^{-6}$ at $N = 20$. Thus, for moderate step counts ($N \le 6$), excluding total-time \ref{C2} remains outside purely probabilistic upper bounds and rests on Carter's physical
argument that biological and stellar timescales stem from independent processes \cite{Carter1983}.

\section{Conclusion} 

By reformulating Carter's hard-steps model through continuous-time phase-type distributions and maxent upper bounds over rate-constrained families, we resolve the two core statistical limitations of prior Bayesian analyses: anthropic likelihood truncation (\ref{L1}) and sensitivity to bounded priors over transition rates (\ref{L2}). Theorems \ref{MaxP}--\ref{FTPH} and Corollary \ref{Th4} deliver a unified three-part verdict across Carter's trichotomy on Earth's habitable window $\ell = [3.8, 5.5]$~Gyr:

\begin{itemize}
\item \textbf{Scenario \ref{C3} ($k < 0$, and $k = 0$ at moderate $N$).} Across the slow-rate families $\mathfrak{F}_{k,N}^{\lambda}$, the worst-case absorption probability decays exponentially as $O(10^{N(k-1)})$ (Theorems \ref{MaxPC3} and \ref{FTMET}). Incorporating mass extinctions into $\frakF_{k,N}^{\lambda,\mu}$ preserves or strengthens this suppression: fixed catastrophe rates depress probabilities algebraically in $\mu$ without altering the slope in $k$ (Theorem \ref{FTPH}.1), while severe extinctions ($\mu_{x,x-1} \ge \lambda_k^{-1}$) sharpen the decay to $O\left(10^{(N+n)(k-1)}\right)$ (Theorem \ref{FTPH}.2). The sufficient condition is satisfied, certifying that technological life is rare under \ref{C3}.

\item \textbf{Scenario \ref{C1} ($k \ge 2$).} Across the dual fast-rate families $\widetilde{\mathfrak{F}}_{k,N}^{\lambda}$ ($\lambda_x \ge \lambda_k$), absorption completes before $a = 3.8$~Gyr and the upper bound collapses doubly exponentially as $O(\lambda_k^{N-1} e^{-3.8\lambda_k})$ (Corollary \ref{Th4}), falling below $2.38 \times 10^{-11}$ already at $k = 2$ for $N \le 6$. Thus, \eqref{rarity} certifies rarity inside $\ell$ under \ref{C1} symmetrically to \ref{C3}---and under Carter's observational reading of the left boundary, empirically disfavors \ref{C1}.

\item \textbf{Scenario \ref{C2} (total-time crossover $\bfE \tau \sim \tau_s$).} Across the intermediate band where cumulative evolutionary time matches the solar lifetime ($\lambda_x \in [0.1, 1]$, extending to $k = 1$ for $N \ge 3$), the upper bounds remain $O(1)$ (Table~\ref{Tab3}). The presented framework is strictly \emph{inconclusive} for \ref{C2}: it neither proves rarity nor supports commonness. However, even best-case homogeneous rates keep $\bfP(\tau \in \ell)$ too small to support the opposite claim that life is common or inevitable.
\end{itemize}

Viewed as a whole, our results close the conceptual loop between Carter's cosmological and astrobiological arguments \cite{Carter1974, Carter1983}. Within Carter's time-homogeneous hard-steps model, hitting Earth's habitable window $\ell$
exhibits the same two-sided parameter sensitivity---exponential or doubly exponential suppression across both half-infinite tails of the rate axis---that characterizes life-permitting intervals in physical fine-tuning \cite{DiazHossjer2022, DiazHossjerMarks2021, DiazHossjerMarks2023, DiazHossjerMathew2024, ChenDiaz2026}. At the same time, making the model assumptions explicit clarifies the precise mathematical boundary of Carter's conclusion: avoiding rarity under these dynamics requires either accepting a \ref{C2} alignment between independent evolutionary and solar timescales or departing from time-homogeneous hard steps in favor of time-inhomogeneous planetary and geochemical gating \cite{MillsEtAl2025}.

\section{Proofs of results}

\begin{proof}[Proof of Theorem \ref{MaxP}]
Let $\tau \sim {\rm PH}\left(\bfS_\calL\right) \in \frakF_N^{\lambda_l,\lambda_u}$, so that $\tau = \sum_{x=0}^{N-1} \tau_x$ with independent $\tau_x \sim {\rm Exp}(\lambda_x)$ and $\lambda_l \le \lambda_x \le \lambda_u$. Let $U_0, \ldots, U_{N-1}$ be iid ${\rm Exp}(1)$ random variables. Then $\tau \stackrel{d}{=} \sum_{x=0}^{N-1} U_x / \lambda_x$, and 
\begin{equation*}
  Z_u \defeq \frac{1}{\lambda_u}\sum_{x=0}^{N-1} U_x \le \sum_{x=0}^{N-1} \frac{U_x}{\lambda_x}
  		\le \frac{1}{\lambda_l}\sum_{x=0}^{N-1} U_x \defeq Z_l,
\end{equation*}
a.s., where $Z_u \sim \Gamma(N, \lambda_u)$ (taken as $0$ when $\lambda_u = \infty$) and $Z_l \sim \Gamma(N, \lambda_l)$ (with the upper inequality vacuous when $\lambda_l = 0$). Since $\tau$ is continuous, $\bfP(\tau \ge a) \le \bfP(Z_l \ge a) = S_{Z_l}(a)$ and $\bfP(\tau > b) \ge \bfP(Z_u > b) = S_{Z_u}(b)$. Hence
\begin{equation*}
  \bfP(\tau \in [a, b]) \le S_{Z_l}(a) - S_{Z_u}(b).
\end{equation*}
Taking the supremum over $\mathfrak{F}_N^{\lambda_l,\lambda_u}$ completes the
proof.
\end{proof}

\begin{proof}[Proof of Theorem \ref{MaxPC3}]
	Let $\tau \sim \mathrm{PH} \left(\bfS_\calL \right) \in  \frakF_{k,N}^\lambda$, so that
	\begin{align}\lb{SumEx}
		\tau = \sum_{x=0}^{N-1} \tau_x,
	\end{align}
	where $\{\tau_x\}_{x=0}^{N-1}$ is a collection of independent exponential random variables $\tau_x\sim{\rm Exp}(\lambda_x)$ such that $\lambda_x < \lambda$. Define the random variable $\calT_0 \defeq \sum_{y > 0} \tau_y$. Then $\calT_0$  is independent of $\tau_0$, and $\tau = \tau_0 +\calT_0$. So 
	\begin{align}
	\begin{aligned}
		\bfP(\tau \in \ell) &= \bfE_{\calT_0}\bfP\giventhat*{a - \calT_0 \le \tau_0 \le b - \calT_0}{\calT_0} \\
					&= \bfE_{\calT_0} g(\lambda_0; \calT_0),
	\end{aligned}
	\end{align}
	where, for fixed $t \ge 0$,
	\begin{align}\lb{glambda}
	\begin{aligned}
		g(\lambda_0; t) &\defeq \bfP(a - t \le \tau_0 \le b - t) \\
			&= 
		\begin{cases}
			e^{-\lambda_0(a -t)} - e^{-\lambda_0(b-t)}, 	& 	\text{ if \ } t \le a, \\
			1 - e^{-\lambda_0(b-t)}, 			&	\text{ if \ } a \le t < b, \\
			0,					&	\text{ if \ } t \ge b.
		\end{cases}
	\end{aligned}
	\end{align}
	
	Next, we prove that $g(\lambda_0,t)$ is increasing in $\lambda_0$ by taking the derivative of $g$ with respect to $\lambda_0$ in the three cases of \eqref{glambda}:
	\begin{itemize}
	\item Case $t \ge b$:
		\begin{align*}
			\frac{\partial g(\lambda_0, t)}{\partial \lambda_0} = 0 \ge 0.
		\end{align*} 
	\item Case $a\le t < b$:
		\begin{align*}
			\frac{\partial g(\lambda_0, t)}{\partial \lambda_0} = (b-t)e^{-\lambda_0(b-t)} \ge 0.
		\end{align*} 
	\item Case $t \le a$:
		\begin{align*}
			\frac{\partial g(\lambda_0,t)}{\partial \lambda_0} &= (b-t)e^{-\lambda_0(b-t)} - (a-t)e^{-\lambda_0(a-t)} \\
					&= e^{-\lambda_0(a-t)} \left[ (b-t)e^{-\lambda_0(b-a)} -(a-t)\right] \\
					&\ge 0,
		\end{align*} 
		since, by assumption $b \ge ae^{\lambda(b-a)} \ge ae^{\lambda_0(b-a)}$, and the bracketed term is nonnegative.
	\end{itemize}
	
	Then, it is enough to prove that $\lambda_0 \mapsto g(\lambda_0,t)$ is increasing, since then we obtain $g(\lambda_0,t) \le g(\lambda,t)$ a.s., and taking expectations, 
	\begin{align}\lb{UpperBound}
		\bfP(\tau_0 + \calT_0 \in \ell) \le \bfP(\tau_{0,\sup} + \calT_0 \in \ell), 
	\end{align}
	where $\tau_{0,\sup} \sim {\rm Exp}(\lambda)$.
	
	In order to generalize the previous reasoning, consider the sequence $\{\tau_{x,\sup}\}_{x=0}^{N-1}$ of iid random variables such that $\tau_{x,\sup} \sim{\rm Exp}(\lambda)$, and define 
	\begin{align*}
		\calT_x \defeq 
		\begin{cases}
			\sum_{y=x+1}^{N-1} \tau_y, & \text{if \ } x < N-1, \\
			0,	& \text{if \ } x=N-1.
		\end{cases}
	\end{align*}
	Then $\calT_x$ is independent of $\tau_0, \ldots, \tau_x$, and 
	\begin{align*}
		\tau = \sum_{i=0}^x \tau_i + \calT_x.
	\end{align*}
	Reasoning as we used to obtain \eqref{UpperBound}, we obtain
	\begin{align*}
		\bfP\left(\sum_{i=0}^x \tau_i + \calT_x \in \ell \right) \le \bfP\left(\sum_{i=0}^{x}\tau_{i,\sup} + \calT_x \in \ell \right).
	\end{align*}
	In particular,
	\begin{align*}
		\bfP(\tau \in \ell) = \bfP\left(\sum_{i=0}^{N-1} \tau_i \in \ell \right) \le \bfP\left( \sum_{i=0}^{N-1}\tau_{i,\sup}  \in \ell \right).
	\end{align*}
	
	Since $\sum_{i=0}^{N-1}\tau_{i,\sup} \sim\Gamma(N,\lambda)$, the proof is complete.
\end{proof}

\begin{proof}[Proof of Theorem \ref{FTMET}]
	Since $\tau_s = 10$, \eqref{FrakF} becomes
\begin{align}\lb{FrakF2}
	\frakF_{k,N}^\lambda \defeq \left\{\mathrm{PH}(\bfS_\calL) : \lambda_x \le \lambda \mathrm{\ for \ } x\in \calX \setminus\{N\} \right\},
\end{align}
for $\lambda = \lambda_k = 10^{k-1}$. Theorem \ref{MaxPC3} applied to $\frakF_{k,N}^\lambda$ implies that, for $\ell = [a,b]$ such that $b\ge ae^{\lambda(b-a)}$,
	\begin{align*}
		\bfP_{k,N}^\lambda(\ell) = \bfP_Z(\ell),
	\end{align*}
	where $Z\sim\Gamma\left(N,\lambda_k\right)$ with density
	\begin{align*}
		f_Z(z) = \frac{\lambda_k^Nz^{N-1}e^{-\lambda_k z}}{(N-1)!} \le \frac{\lambda_k^Nz^{N-1}}{(N-1)!},
	\end{align*}
	where the inequality is satisfied whenever $k \le 0$. Therefore, 
	\begin{align*}
		\bfP_Z(\ell) &= \int_\ell f_Z(z)\d z \le \abs{\ell} \frac{\lambda^Nb^{N-1}}{(N-1)!} 
	\end{align*}
	Then, for $\ell = [3.8, 5.5]$, since $3.8 \times e^{\lambda_k(5.5-3.8)} < 5.5$ when $k\le 0$, the conditions of Theorem 		\ref{MaxPC3} are satisfied and
	\begin{align}\lb{Bound}
		\bfP_Z(\ell) &\le 1.7\times \frac{10^{N(k-1)} \times 5.5^{N-1}}{(N-1)!}
						= O\left(10^{N(k-1)}\right).
	\end{align}
	In any case, $\bfP_Z(\ell)$ can be exactly calculated using properties of the gamma function:
		\begin{align}\lb{ExactErlang}
		\bfP_Z(\ell) 
			&= \sum_{i=0}^{N-1} \frac{\lambda^i}{i!}\left(e^{-3.8\lambda}\cdot 3.8^i - e^{-5.5\lambda}\cdot 5.5^i  \right).
	\end{align}
	
\end{proof}

\begin{proof}[Proof of Theorem \ref{FTPH}] 
	We first introduce the matrix of backward transition rates 

\begin{align}\lb{Smustar}
	\bfS_{\calM} = 
	\begin{pmatrix}
		-0 			&	0 			& 	0			& 	0			& 	\cdots	& 	0	\\
		\mu_{10}	& 	-\mu_1		&	0			&	0			& 	\cdots	& 	0	\\
		\mu_{20}	&	\mu_{21}	&	-\mu_2		&	0			& 	\cdots	& 	0	\\
		\vdots		&	\vdots		&	\vdots		&	\vdots		&	\vdots	&	\vdots	\\
		\mu_{N-1,0}	&	\mu_{N-1,1}	&	\mu_{N-1,2}	&	\mu_{N-1,3}	&	\cdots	&	-\mu_{N-1}
	\end{pmatrix},
\end{align}
where 
\begin{align}\lb{Mui}
	0 \le \mu \le \mu_i = \sum_{j=0}^{i-1}\mu_{i,j}, 
\end{align}
for all $i \in \{1, \ldots, N-1\}$. Then, for $\bfS_{\calL\calM} \defeq \bfS_\calL +\bfS_\calM$, we define
\begin{align}\label{FrakF3}
\begin{aligned}
	\frakF_{k,N}^{\lambda,\mu} \defeq \bigl\{{\rm PH}(\bfS_{\calL\calM}) : &\lambda_x \le 10^{k-1} {\rm \ for\ } x\in \calX^* {\rm 		\ and\ } \mu_x \ge \mu {\rm \ for\ } x \in \calX^* \setminus \{0\}\bigr\},
\end{aligned}
\end{align}
with maximizing probability
\begin{align*}
	\bfP_{k,N}^{\lambda,\mu}(\ell) &\defeq \sup_{\bfP \in \frakF_{k,N}^{\lambda,\mu}} \bfP\left(\ell; \bfS_{\calL\calM}\right).
\end{align*}

	Now, for $x \in \calX\setminus\{0\}$, let $J_x(t)$ be the number of forward jumps $x - 1 \to x$ during $[0, t]$, and for $x 		\in \calX^*\setminus\{0\}$, let $D_x(t)$ be the number of backward jumps from state $x$ into $\{0, \ldots, x - 1\}$ during $[0, t]	$. That is, $\{J_{x+1}(t): t \in [0,b]\}$ and $\{D_x(t): t \in [0,b]\}$ are two counting processes with respective predictable intensities $	\lambda_x \bb1_{\left\{X_{t^-} = x\right\}}$ and $\mu_x \bb1_{\left\{X_{t^-} = x\right\}}$, with $\mu_x$ as in \eqref{Mui}. Then
	\begin{align}\lb{martingales}
	\begin{aligned}
		J_{x+1}(t) - \lambda_x \int_0^t \bb1_{\left\{X_{s} = x\right\}} \d s 
		\qquad \text{and} \qquad D_x(t) - \mu_x \int_0^t \bb1_{\left\{X_{s} = x\right\}} \d s
	\end{aligned}
	\end{align}
	are martingales with respect to their histories. Taking expectations at $t=b$ in \eqref{martingales}, gives
	\begin{align}\lb{Expecs}
  		\bfE J_{x+1} = \lambda_x \bfE T_x \qquad \text{and} \qquad \bfE D_x = \mu_x \bfE T_x,
	\end{align}
	where $T_x \defeq \int_0^b \bb1_{\{X_t = x\}}\,\d t$ is the time spent in state $x$ during $[0, b]$ 							\cite{FlemingHarrington2005}. Therefore,
	\begin{align}\lb{BoundJ}
  		\bfE J_{x+1} = \lambda_x \bfE T_x \le b\,\lambda_x \bfE J_x \le b\,\lambda_k \bfE J_x,
	\end{align}
	where the equality is obtained from \eqref{Expecs}, the second inequality follows from \eqref{FrakF3}, and the first 			inequality follows from
	\begin{align*}
		T_x = \int_0^b \bb1_{\{X_t = x\}}\,\d t \le \int_0^b J_x \d t = bJ_x.
	\end{align*}
						
	Moreover, whenever $\mu_x > 0$, 
	\begin{align}\lb{BoundJ2}
  		\bfE J_{x+1} = \frac{\lambda_x}{\mu_x}\bfE D_x \le \frac{\lambda_x}{\mu_x} \bfE J_x,
	\end{align}
	where the equality was obtained using \eqref{Expecs} and the inequality follows from $D_x \le J_x$, since every exit of $x$ 	into $\{0, \ldots, x-1\}$ must be preceded by an entry $x-1 \to x$. In particular, on the $n$ states satisfying $\mu_{x,x-1} \ge 	\lambda_k^{-1}$ (and thus $\mu_x \ge \lambda_k^{-1}$), we have from \eqref{BoundJ2} that
	\begin{align}\lb{BoundJ3}
		\bfE J_{x+1} \le \lambda_k^2 \bfE J_x. 
	\end{align}	
	Starting from $\bfE J_1 = \lambda_0 \bfE T_0 \le \lambda_kb$ and iterating from $x = 1$ to $N - 1$, applying 				\eqref{BoundJ3} on those $n$ states and \eqref{BoundJ} on the remaining $N - 1 - n$ states, gives
	\begin{align}\lb{FinalBound}
	\begin{aligned}
  	\bfP(\tau \in \ell) \le \bfP(\tau \le b) = \bfE J_N &\le (b\lambda_k)(b\lambda_k)^{N-1-n}(\lambda_k^2)^n 
  								= b^{N-n}\lambda_k^{N+n},
	\end{aligned}
	\end{align}
	since $N$ is absorbing ($J_N = \bb1_{\{\tau \le b\}}$). Taking the supremum over $\frakF_{k,N}^{\lambda,\mu}$ yields
	$$\bfP_{k, N}^{\lambda,\mu}(\ell) = O\left(\lambda_k^{N+n}\right) = O\left(10^{(N+n)(k-1)}\right),$$
	proving Theorem \ref{FTPH}.2. Theorem \ref{FTPH}.1 follows from taking $n=0$. Moreover, for fixed $\mu > 0$, iterating 		\eqref{BoundJ2} with $\mu_x \ge \mu$, for each $x = 1, \ldots, N - 1$, in place of \eqref{BoundJ} and \eqref{BoundJ3}, obtains  
	$$\bfP_{k, N}^{\lambda,\mu}(\ell) \le \left(b/\mu^{N-1}\right)\lambda_k^N.$$
\end{proof}

\begin{proof}[Proof of Corollary \ref{Th4}]
	Setting $\lambda_l = \lambda_k = 10^{k-1}$ and $\lambda_u = \infty$ in Theorem \ref{MaxP} yields $\widetilde\bfP_{k,		N}^{\lambda}(\ell) \le S_{Z_k}(a)$, where $Z_k \sim \Gamma(N, \lambda_k)$ has survival function 
	\begin{align*}
		S_{Z_k}(a) = e^{-a\lambda_k}\sum_{i=0}^{N-1}\frac{(a\lambda_k)^i}{i!}.
	\end{align*}
	Whenever $a\lambda_k \ge 1$ (which holds for every $k \ge 1$ when $a = 3.8$), $(a\lambda_k)^i \le (a\lambda_k)^{N-1}$ for 	all $0 \le i \le N-1$, so
	\begin{align*}
 		S_{Z_k}(a) \le e^{-a\lambda_k}(a\lambda_k)^{N-1}\sum_{i=0}^{N-1}\frac{1}{i!} 
  			< e\,a^{N-1}\lambda_k^{N-1}e^{-a\lambda_k} 
  			= O\left(\lambda_k^{N-1}e^{-a\lambda_k}\right).
	\end{align*}
	Substituting $\lambda_k = 10^{k-1}$ gives $$S_{Z_k}(a) = O\!\left(10^{(N-1)(k-1)}e^{-a 10^{k-1}}\right),$$ which decays doubly 	exponentially in $k$ for any fixed $N$.
\end{proof}


\textbf{Data availability} Code to reproduce all tables, figures, and numerical checks is openly available at \url{https://github.com/danielandresgp/carter-phase-type} (archived at Zenodo, DOI: 10.5281/zenodo.24730395).

\textbf{Acknowledgements} The author originally developed all methods and mathematical arguments needed to prove the main results without the use of AI tools, and he was aware of all their proofs. During subsequent refinement of the manuscript with AI assistance, the author used Gemini Neon for brainstorming, clarity of exposition, improvement of results, and generation of tables and figures. In particular, Gemini highlighted an overlooked scenario in the proof of Theorem \ref{MaxPC3}, where it suggested using the function $g$ in \eqref{glambda}, and formalized the heuristics of Theorem \ref{FTPH} provided by the author.


\bibliographystyle{unsrt}
\bibliography{/Users/daangapa/Documents/Research/daangapaBibliography.bib}

\end{document}

%% file: Conventions.tex
\usepackage{amsmath,amssymb,amsthm,mathtools, bm, bigints, dsfont}
\usepackage{multirow}
\usepackage{enumerate}
\usepackage{latexsym}
\usepackage[mathscr]{euscript}
\usepackage{color, xcolor}
\usepackage[font=footnotesize, labelfont=sc]{caption}
\usepackage{array}
\usepackage{flafter}
\usepackage{layout}
\usepackage{graphicx}
\usepackage{wrapfig}
\usepackage{epstopdf}
\usepackage[utf8]{inputenc}
\usepackage{xfrac}
\usepackage{algorithm}
\usepackage{algpseudocode}
\usepackage{enumitem}
\usepackage{hyperref}
\hypersetup{
    colorlinks=true,
    linkcolor=cyan,
    filecolor=magenta,      
    urlcolor=blue,
    citecolor=blue,
    }

\theoremstyle{plain}
  \newtheorem{theorem}{Theorem}
  \newtheorem{corollary}{Corollary}

\theoremstyle{definition}

\theoremstyle{remark}

 \newcommand*{\defeq}{\mathrel{\vcenter{\baselineskip0.5ex \lineskiplimit0pt 
                     \hbox{\scriptsize.}\hbox{\scriptsize.}}}%
                     =}

\DeclarePairedDelimiter{\abs}{\lvert}{\rvert}  

\def\d{\mathrm{d}}
\def\Var{\mathrm{Var}}

\DeclarePairedDelimiterX{\divx}[2]{(}{)}{%
  #1\;\delimsize\|\;#2%
}

\makeatletter
\newcommand{\@giventhatstar}[2]{\left(#1\;\middle|\;#2\right)}
\newcommand{\@giventhatnostar}[3][]{#1(#2\;#1|\;#3#1)}
\newcommand{\giventhat}{\@ifstar\@giventhatstar\@giventhatnostar}
\makeatother

\newcommand\restr[2]{{
  \left.\kern-\nulldelimiterspace 
  #1 
  \littletaller 
  \right|_{#2} 
  }}

\newcommand{\littletaller}{\mathchoice{\vphantom{\big|}}{}{}{}}

\def\sfT{\mathsf{T}}

\def\calL{\mathcal{L}}
\def\calM{\mathcal{M}}

\def\calQ{\mathcal{Q}}

\def\calT{\mathcal{T}}

\def\calX{\mathcal{X}}

\def\frakF{\mathfrak{F}}

\def\bbR{\mathbb{R}}

\def\bbZ{\mathbb{Z}}

\def\beq{\begin{equation}}
\def\eeq{\end{equation}}
\def\bal{\begin{align}\begin{aligned}}
\def\eal{\end{align}\end{aligned}}
\def\lb{\label}

\def\bfE{\mathbf E}

\def\bfP{\mathbf P}
\def\bfQ{\mathbf Q}

\def\bfS{\mathbf S}

\def\bfa{\mathbf a}

\def\bb1{\mathds{1}} 
\def\bf1{\b 1}